\documentclass[aps,pra,twocolumn,floats,showpacs,superscriptaddress]{revtex4-1}
\usepackage{amsfonts}

\usepackage{graphicx,epsfig}
\usepackage{times}
\usepackage{graphics,dcolumn,bm,float}
\usepackage{amssymb,amsmath,rotate,color}
\usepackage[title,titletoc,toc]{appendix}
\usepackage[colorlinks,linkcolor=blue,citecolor=blue,urlcolor=blue,hyperindex,breaklinks]{hyperref}
\usepackage[mathlines]{lineno}
\usepackage{placeins}

\begin{document}
\title{Attainable Quantum Speed Limits Universal for Qubit Evolutions}
\author{Zi-yi Mai}
\author{Chang-shui Yu}
\email{ycs@dlut.edu.cn}
\affiliation{School of Physics, Dalian University of Technology, Dalian 116024, P.R. China}

\begin{abstract}
Quantum speed limits (QSLs) provide fundamental lower bounds on the minimum
time required for quantum evolution and play a central role in quantum
settings. Most existing QSLs are formulated for prescribed dynamical
processes and quantify how efficiently a given evolution proceeds relative
to its theoretical limit. A more fundamental yet largely unexplored problem
is to determine the shortest physically achievable evolution connecting an
arbitrary pair of initial and target states. Here we address this problem
for general qubit systems by developing a geometric framework for arbitrary
state transformations. We introduce a distance measure that decomposes the
transformation into angular and radial components associated with coherent
rotations of eigenvectors and dissipative changes of eigenvalues,
respectively. This decomposition leads to a unified quantum speed limit
applicable to both unitary and nonunitary dynamics, governed by the
generalized energy fluctuation and the rate of purity variation. More
importantly, we explicitly identify the shortest evolution trajectory and
construct the corresponding time-optimal dynamics for arbitrary pairs of
qubit states. The resulting bound is therefore operationally attainable and
provides the minimum evolution time among all admissible dynamical processes
connecting the prescribed states. Our results establish a constructive
solution to the state-transformation problem for qubits and provide a
fundamental benchmark.
\end{abstract}

\maketitle
\date{\today }

\section*{introduction}

Quantum speed limits (QSLs) establish fundamental constraints on the minimum
time required for quantum-state evolutions. Since the pioneering works of
Mandelstam, Tamm, Margolus and Levitin \cite%
{Mandelstam1991,MARGOLUS1998188,PhysRevLett.103.160502}, which give bounds
on the evolution time between two orthogonal pure states, QSLs have become a
cornerstone of quantum dynamics, providing ultimate performance limits for
quantum computation, communication, metrology, thermodynamics, and control
\cite{frey2016quantum,Deffner_2017}. QSL theories have been extended to the
evolutions between non-orthogonal states \cite%
{fleming1973unitarity,uffink1993rate,Deffner_2013,PhysRevResearch.5.043234,zhang2018quantum,zhang2023quantum,PhysRevLett.91.180403}
and mixed states \cite%
{PhysRevLett.120.060409,Huang_2022,PhysRevA.67.052109,PhysRevA.98.042132},
to systems with time-dependent Hamiltonians \cite%
{PhysRevLett.65.1697,mmzc-fyr9}, open systems \cite%
{PhysRevLett.110.050402,Campaioli2019tightrobust,PhysRevA.95.022115,PhysRevLett.110.050403,PhysRevA.108.012204,srivastav2025family,xuan2025quantum,liu2023initial}
and even classical systems \cite%
{PhysRevLett.120.070402,PhysRevLett.120.070401}. In addition, related
advances have also revealed nontrivial connections between speed limits and
quantum resources including entanglement \cite%
{PhysRevA.91.022102,Zander_2007,PhysRevA.78.042305,doi:10.1142/S0217732325500701,pandey2023speed}%
, coherence \cite%
{MONDAL2016689,PhysRevA.93.052331,PhysRevA.102.053716,PhysRevResearch.2.023125}
and other properties \cite{ghr4-d2vb,mohan2022quantum,PhysRevA.104.042202,
PhysRevLett.109.233601,
PhysRevLett.111.010402,sun2015quantum,PhysRevA.89.012307,PhysRevResearch.6.013317,PhysRevA.89.012307,PhysRevA.103.062204,Hou_2015,PhysRevA.95.052104,hasegawa2023unifying,nicholson2020time}%
.

From the geometric nature, QSL is fundamentally related to the
distinguishability between the initial and final states and the speed at
which the system traverses the underlying state space, which has inspired
numerous QSL formulations based on different notions of distance and
dynamical speed, generating increasingly tighter lower bounds for a variety
of settings \cite%
{frey2016quantum,Deffner_2017,PhysRevLett.120.060409,PhysRevLett.110.050402,PhysRevA.72.042331,zhang2023quantum,PhysRevLett.120.060409,Campaioli2019tightrobust,PhysRevX.6.021031}%
. However, most existing QSLs provide only lower bounds on evolution time
(at least whose saturation is hard to explicitly give), which determine
how fast a quantum process cannot be, but generally do not determine whether
the bound can actually be achieved. Consequently, a QSL is often a kinematic
statement rather than a constructive characterization of physical dynamics.
From both conceptual and practical perspectives, however, the attainability
of a speed limit is as important as the limit itself. A fundamental bound
acquires operational significance only when there exists a physical process
capable of saturating it.

The QSL saturation has attracted increasing interest from different
perspectives including low-dimensional unitary dynamics \cite%
{Mandelstam1991,MARGOLUS1998188,PhysRevLett.120.060409}, nonunitary dynamics
with distinct connotations \cite%
{Campaioli2019tightrobust,mai2023tight,mai2024,mai2025,maiquantum}, and
widespread particular cases of specific Hamiltonians, constrained control
protocols and special classes of quantum states. A general framework capable
of determining both the minimum evolution time and an explicit
QSL-saturating dynamics for arbitrary state transformations is still
lacking. The challenge becomes particularly pronounced for open quantum
systems. Unlike unitary dynamics, which preserve the spectrum of the density
operator, nonunitary processes allow transitions between states with
different eigenvalue distributions and purities. Consequently, the
accessible state space extends beyond a single unitary orbit, and the
characterization of optimal trajectories becomes substantially more
complicated. Thus, it remains unclear whether arbitrary pairs of quantum
states can always be connected through an evolution that attains the
corresponding QSL.

In this paper, we answer this question affirmatively for arbitrary qubit
states. We introduce a unified representation of qubit density operators
that treats unitary and nonunitary transformations on an equal footing.
Within this framework, the minimum-time transformation between two
prescribed states acquires a simple geometric interpretation, leading to a
QSL determined solely by the intrinsic relation between the initial and
target states. More importantly, we explicitly construct the corresponding
dynamical evolution and prove that the derived QSL is always attainable.
Therefore, the obtained bound is not merely a kinematic constraint but a
realizable limit associated with a concrete physical process. Our framework
establishes a direct correspondence between state-space geometry and
dynamical implementation, thereby converting the attainability problem from
an existence question into a constructive one. The present results provide a
complete attainable quantum speed limit for arbitrary qubit-state
transformations, encompassing pure and mixed states as well as unitary and
nonunitary evolutions within a unified description. Beyond clarifying the
physical meaning of quantum speed limits, our work offers a general approach
to time-optimal state preparation, quantum control, and resource-efficient
quantum information processing.

\section*{Distance of quantum states}

\begin{figure}[tbp]
\includegraphics[width=0.38\textwidth]{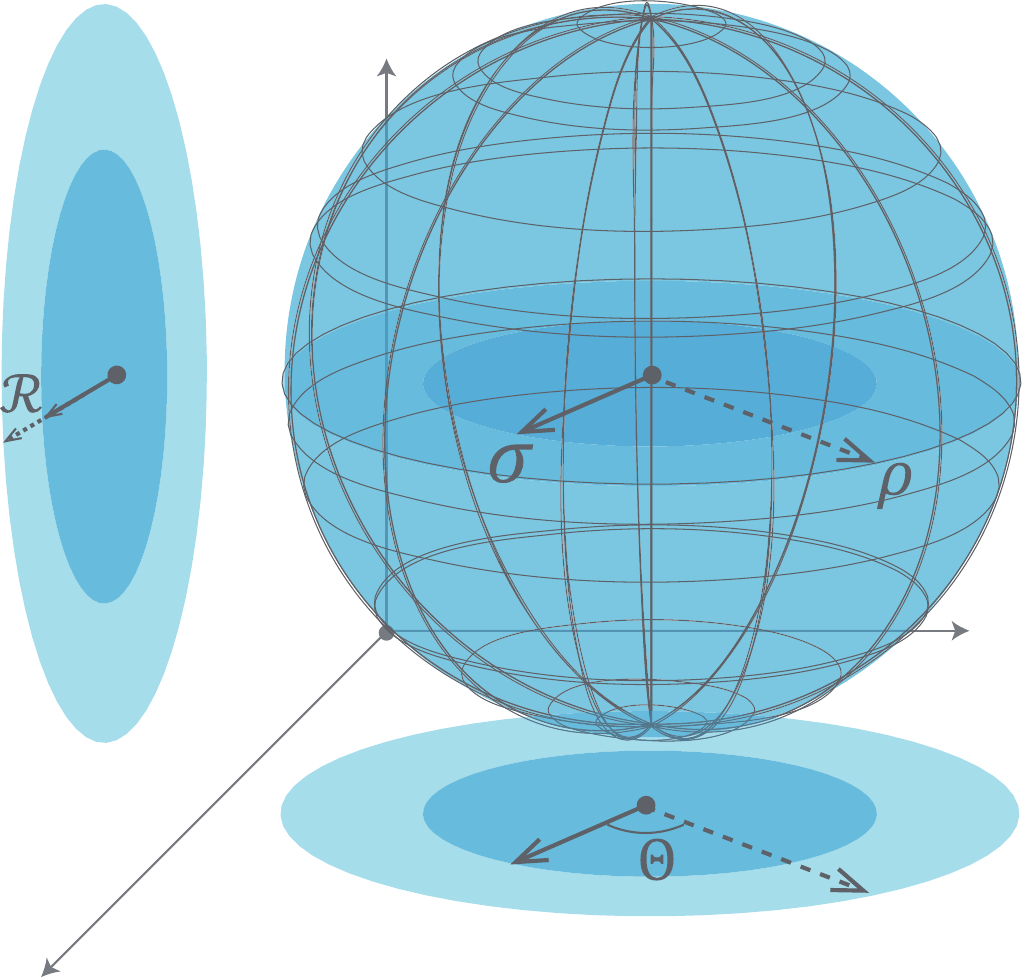}
\caption{The geometric space of the states in the Bloch sphere, any two
states $\protect\rho $ and $\protect\sigma $ can be represented by vectors
within the Bloch sphere. The left projection shows the difference of the
length of the vectors. The lower projection shows the intersection angle of
the vectors.}
\label{geometric_fig}
\end{figure}

To begin with, we need to clarify the explicit definition of the distance of
a pair of states. Let's consider two N-dimensional quantum states $\rho $
and $\sigma $. We define the angle between the two states as
\begin{equation*}
\Theta (\rho ,\sigma )=%
\begin{cases}
\arccos \frac{\mathrm{Tr}\rho \sigma -\frac{1}{N}}{\sqrt{\mathrm{Tr}\rho
^{2}-\frac{1}{N}}\sqrt{\mathrm{Tr}\sigma ^{2}-\frac{1}{N}}}, &
\mbox{ $\rho$,
$\sigma\neq \frac{\mathbb I}{N}$}, \\
0, & \mbox{otherwise.}%
\end{cases}%
,
\end{equation*}%
and the difference of their polarization vector lengths as
\begin{equation}
\mathcal{R}(\rho ,\sigma )=\left\vert \sqrt{\mathrm{Tr}\rho ^{2}-\frac{1}{N}}%
-\sqrt{\mathrm{Tr}\sigma ^{2}-\frac{1}{N}}\right\vert .  \label{d}
\end{equation}%
Thus, the distance between the two states $\rho $ and $\sigma $ can be
defined by the sum of $\Theta$ and $\mathcal R$ as
\begin{equation}
S(\rho ,\sigma )=\frac{2}{\pi }\sqrt{\mathrm{Tr}\rho _{\star }^{2}-\frac{1}{N%
}}\Theta (\rho ,\sigma )+\mathcal{R}(\rho ,\sigma )  \label{S}
\end{equation}%
with $\rho _{\star }$ denoting the state with lower purity between $\rho $
and $\sigma $. We show that $S(\rho ,\sigma )$ is a good distance metric in
Appendices. Namely, $S(\rho ,\sigma )$ is symmetric under exchanging $\rho $
and $\sigma $, it is non-negative and vanishes iff $\rho =\sigma $, and it
satisfies the triangular inequality. An intuitive geometry of the distance
is given for the qubit case in FIG. \ref{geometric_fig}, where it
demonstrates that the distance can always be understood as the sum of the
radial 'distance' $\mathcal{R}$ and the angular 'distance' $\Theta $. In
particular, for the qubit system, $\Theta (\rho ,\sigma )$ can be rewritten
as
\begin{equation}
\Theta (\rho ,\sigma )=2\arccos \left\vert \left\langle \rho |\sigma
\right\rangle \right\vert   \label{theta2}
\end{equation}%
with $\left\vert \rho \right\rangle $ and $\left\vert \sigma \right\rangle $
denoting the eigenvector corresponding to the maximal eigenvalue, i.e., the
pure states closest to $\rho $ and $\sigma $, respectively. Besides the
geometric meanings, one can also find that the distance is closely related
to the purity difference and the overlap of the two states, which can be
easily determined in practical experiments.

\section*{QSL for a general evolution}

Given the distance, we can derive the QSL for a general evolution from $\rho
_{0}$ to $\rho _{\tau }$ governed by the master equation $\dot{\rho}_{t}=%
\mathcal{L}(\rho _{t})$. Consider the distance between the initial and final
states, we can formally write
\begin{equation}
S(\rho _{0},\rho _{\tau })\leq \int_{0}^{\tau }S(\rho _{t},\rho
_{t+dt})=\tau \left( \frac{2}{\pi }\left\langle \omega _{t}\right\rangle
_{\tau }+\left\langle u_{t}\right\rangle _{\tau }\right) ,  \label{qslp}
\end{equation}%
where $\left\langle \cdot \right\rangle _{\tau }=\frac{1}{\tau }%
\int_{0}^{\tau }\cdot dt$ represent the average evolution speed,
\begin{eqnarray}
\omega _{t} &=&\sqrt{\mathrm{Tr}\rho _{t}^{2}-\frac{1}{N}}\frac{\Theta (\rho
_{t},\rho _{t+dt})}{dt}  \notag  \label{w} \\
&=&\sqrt{{{\mathrm{Tr}\dot{\rho}_{t}^{2}-(\mathrm{Tr}\rho _{t}\dot{\rho}%
_{t})^{2}/(\mathrm{Tr}\rho _{t}^{2}-\frac{1}{N})}}}
\end{eqnarray}%
denotes the angular speed, and
\begin{equation}
u_{t}=\frac{\left\vert \mathrm{Tr}\dot{\rho}_{t}\rho _{t}\right\vert }{\sqrt{%
\mathrm{Tr}\rho _{t}^{2}-\frac{1}{N}}},
\end{equation}%
the changing rate of the purity, is the radial speed. All the derivations
are given in the APPENDIX. Thus Eq. (\ref{qslp}) directly leads to the QSL as
\begin{equation}
\tau \geq \tau _{qsl}=\frac{S(\rho _{0},\rho _{\tau })}{\frac{2}{\pi }%
\left\langle \omega _{t}\right\rangle _{\tau }+\left\langle
u_{t}\right\rangle _{\tau }},  \label{qsl}
\end{equation}%
which is our \textit{main result}.

The radial speed  $u_{t}\leq \sqrt{\mathrm{Tr\dot{\Lambda}_{t}^{2}}}$ with $%
\Lambda _{t}$ is the diagonal matrix with eigenvalues of $\rho _{t}$ gives
an upper bound. $\left\langle u_{t}\right\rangle _{\tau }$ in Eq. (\ref{qsl}%
) can be replaced by this upper bound to obtain an alternative QSL, which is
also suitable for the current job. The angular speed can be rewritten in the
other form. Considering the eigen-decomposition $\rho _{t}=U_{t}\Lambda
_{t}U_{t}^{\dagger }$ with $U_{t}$ representing the unitary eigenvector
matrix, one can write the derivative of $\dot{\rho}_{t}$ as
\begin{equation}
\dot{\rho}_{t}=-i\left[ H_{t}^{\mathrm{eff}},\rho _{t}\right] +U_{t}\dot{%
\Lambda}_{t}U_{t}^{\dagger },  \label{dyna_gener}
\end{equation}%
with $H_{t}^{\mathrm{eff}}=i\dot{U}_{t}U_{t}^{\dagger }$. Thus the angular
speed can be rewritten as
\begin{equation*}
\omega _{t}^{2}=2\left( \Delta H_{t}^{\mathrm{eff}}\right) ^{2}+\frac{%
\mathrm{Tr}\dot{\Lambda}_{t}^{2}\left( \mathrm{Tr}\Lambda _{t}^{2}-\frac{1}{N%
}\right) -\left( \mathrm{Tr}\Lambda _{t}\dot{\Lambda}_{t}\right) ^{2}}{%
\mathrm{Tr}\Lambda _{t}^{2}-\frac{1}{N}},
\end{equation*}%
where $\Delta H_{t}^{\mathrm{eff}}=\sqrt{\mathrm{Tr}\rho _{t}^{2}\left(
H_{t}^{\mathrm{eff}}\right) ^{2}-\mathrm{Tr}\left( \rho _{t}H_{t}^{\mathrm{%
eff}}\right) ^{2}}$ is the generalized variance of the Hamiltonian $H_{t}^{%
\mathrm{eff}}$, and the second term corresponds to the changing rate of the
eigenvalues of $\rho _{t}$ similar to $u_{t}$. The second term vanishes for
the unitary dynamics or for the system spanned by two energy levels, which
means the angular speed is rigorously the generalized variance of the energy
in the two cases. In addition, the first term in $\omega_t$ is
generally considered as the generalized speed derived from the MT bound,
which is regarded as the quantum part of the total evolution speed, and the
second term, as well as the radial speed $u_{t}$, is considered as the
classical part.

\section*{Attainable QSL and the optimal dynamics for any given pair of
states }

Let $\rho _{0}$ be a qubit state
\begin{equation}
\rho _{0}=\lambda \left\vert 0\right\rangle \left\langle 0\right\vert
+(1-\lambda )\left\vert 1\right\rangle \left\langle 1\right\vert ,\lambda
\geq 1-\lambda ,  \label{initial_sta}
\end{equation}%
with $\left\vert 0\right\rangle $ and $\left\vert 1\right\rangle $ denoting
its eigenstates. Suppose $\rho _{0}$ evolves to the final state
\begin{equation}
\rho _{\tau }(\theta )=\frac{\mathbb{I}_{2}}{2}+p(\eta )[\cos \theta \sigma
_{z}+\sin \theta (\sigma _{x}\cos \phi -\sigma _{y}\sin \phi )],
\label{final_sta2}
\end{equation}%
where $p(\eta )=\eta -\frac{1}{2}$, $\theta $ and $\phi $ are real, and $%
\mathbb{I}_{2}$ and $\sigma _{i},i=x,y,z$ denote the identity matrix and the
Pauli matrices in the $\rho _{0}$ representation. Obviously, $\rho _{\tau }$
represents a general qubit state. We will construct the optimal dynamics
saturating our QSL.

(i) Suppose $\lambda \geq \eta $ which indicates T$\mathrm{r}\rho
_{0}^{2}\geq \mathrm{Tr}\rho _{\tau }^{2}\overset{\triangle }{=}\mathrm{Tr}%
\rho _{\star }^{2}$, we will consider two evolution durations. In the first
duration $t\in \lbrack 0,\tau _{1}]$, let $\rho _{0}$ undergo an amplitude
damping dynamics $\dot{\rho}_{t}=\frac{\gamma }{2}\left( 2\sigma _{+}\rho
_{t}\sigma _{-}-\left\{ \sigma _{-}\sigma _{+},\rho _{t}\right\} \right) %
\label{jc} $ with $\sigma _{+}=\left\vert 1\right\rangle \left\langle
0\right\vert $ and $\sigma _{-}=\left\vert 0\right\rangle \left\langle
1\right\vert $. At the moment $\tau _{1}=\frac{1}{\gamma }\ln \frac{\lambda
}{\eta }$, one will find $\rho _{\tau _{1}}=\eta \left\vert 0\right\rangle
\left\langle 0\right\vert +\left( 1-\eta \right) \left\vert 1\right\rangle
\left\langle 1\right\vert . \label{rhot1_jc} $ It is interesting that $%
\omega _{t}$ vanishes within the duration $[0,\tau _{1}]$, and the length of
the radial path is
\begin{equation}
\int_{0}^{\tau _{1}}dtu_{t}=\int_{0}^{\tau _{1}}dt\sqrt{2}\lambda \gamma
e^{-\gamma t}=\sqrt{2}\left( \lambda -\eta \right) .  \label{IC_jc}
\end{equation}%
Thus the initial state $\rho _{0}$ has evolved into an intermediate state $%
\rho _{\tau _{1}}$ isospectral to the final state $\rho _{\tau }$.

Next let the state $\rho _{\tau _{1}}$ undergo a unitary dynamics in the
second duration $[\tau_1,\tau_1+\tau_2]$ governed by the Hamiltonian
\begin{equation}
H_{\phi }=\frac{\delta }{2}e^{i(\phi -\frac{\pi }{2})}\left\vert
0\right\rangle \left\langle 1\right\vert +h.c.  \label{psi_H}
\end{equation}%
with $\delta =E_{0}-E_{1}>0$. The final state in this duration is given by $%
\rho _{\tau_1+\tau _{2}}=\rho _{\tau }(\delta \tau _{2})$, which shows that $%
\rho _{\tau_1+\tau _{2}}=\rho _{\tau }(\theta )$ for $\tau _{2}=\theta
/\delta $. Within the duration $t\in \lbrack \tau _{1},\tau ]$, the radial
speed is not involved, and the length of angular path is
\begin{eqnarray}
\int_{\tau _{1}}^{\tau }dt\omega _{t} &=&\int_{\tau _{1}}^{\tau }dt\sqrt{%
\frac{\mathrm{Tr}\dot{\rho}_{t^{\prime }}^{2}\left( \mathrm{Tr}\rho
_{t^{\prime }}^{2}-\frac{1}{2}\right) -\left( \mathrm{Tr}\rho _{t^{\prime }}%
\dot{\rho}_{t^{\prime }}\right) ^{2}}{\mathrm{Tr}\rho _{t^{\prime }}^{2}-%
\frac{1}{2}}}  \notag \\
&=&\int_{\tau _{1}}^{\tau }dt\sqrt{\mathrm{Tr}\dot{\rho}_{t^{\prime }}^{2}}%
=\delta \sqrt{2}\left( \eta -\frac{1}{2}\right) (\tau -\tau _{1})  \notag \\
&=&\sqrt{\mathrm{Tr}\rho _{\star }^{2}-\frac{1}{2}}\theta .  \label{IQ_jc}
\end{eqnarray}%
Combining Eq. (\ref{IC_jc}) and Eq. (\ref{IQ_jc}) in the whole duration $%
\lbrack 0,\tau ]$ indicates
\begin{eqnarray}
\int_{0}^{\tau }dt\omega _{t}&=&\int_{\tau _{1}}^{\tau }dt\omega _{t}=\sqrt{%
\mathrm{Tr}\rho _{\star }^2-\frac{1}{2}}\Theta (\rho _{0},\rho _{\tau }), \\
\int_{0}^{\tau }dtu_{t}&=&\int_{0}^{\tau _{1}}dtu_{t}=\mathcal{R}(\rho
_{0},\rho _{\tau }),  \label{eq}
\end{eqnarray}%
which means the attainable optimal-time evolution.

(ii) If $\lambda<\eta$, it implies $\mathrm{Tr}\rho _{\tau}^{2}>\mathrm{Tr}%
\rho_0^2=\mathrm{Tr}\rho _{\star }^{2}$. One can convert $\rho _{0}$ to an
intermediate state $\rho _{\tau _{1}}$ governed by the Hamiltonian $H_\phi$
as Eq. (\ref{psi_H}) with $\tau_1=\theta/\delta$. Then we let $\rho _{\tau
_{1}}$ undergo the same amplitude damping dynamics as in (i) for $%
\tau-\tau_1=\frac{1}{\gamma}\ln{\frac{1-\lambda}{1-\eta}}$. Thus, we will
arrive at $\rho _{\tau }$ and the details are given in APPENDIX, which also shows
the attainable optimal-time evolution.

\begin{figure}[tbp]
\centering
\includegraphics[width=0.466\linewidth]{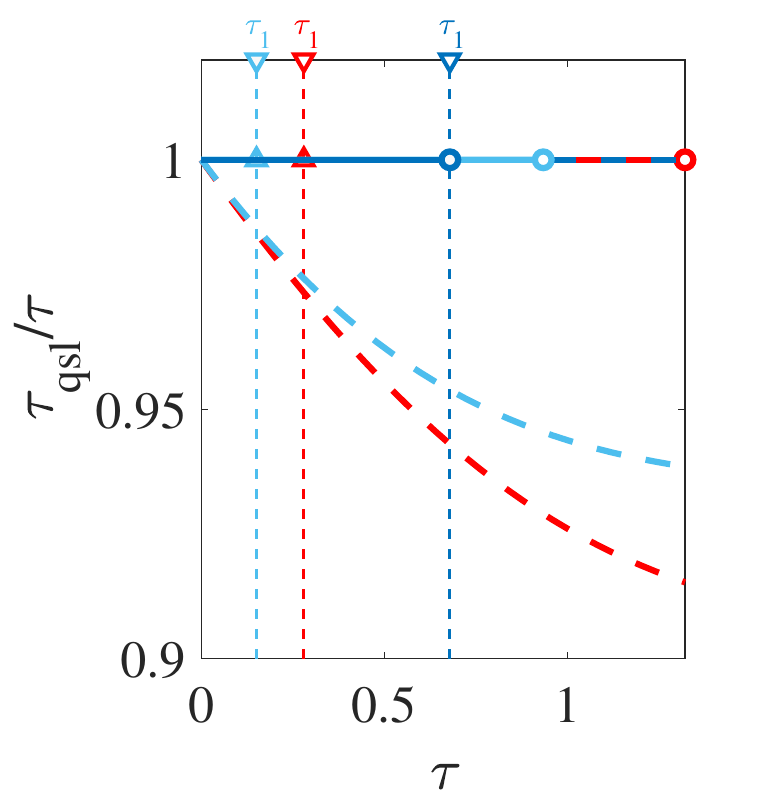}  %
\includegraphics[width=0.504\linewidth]{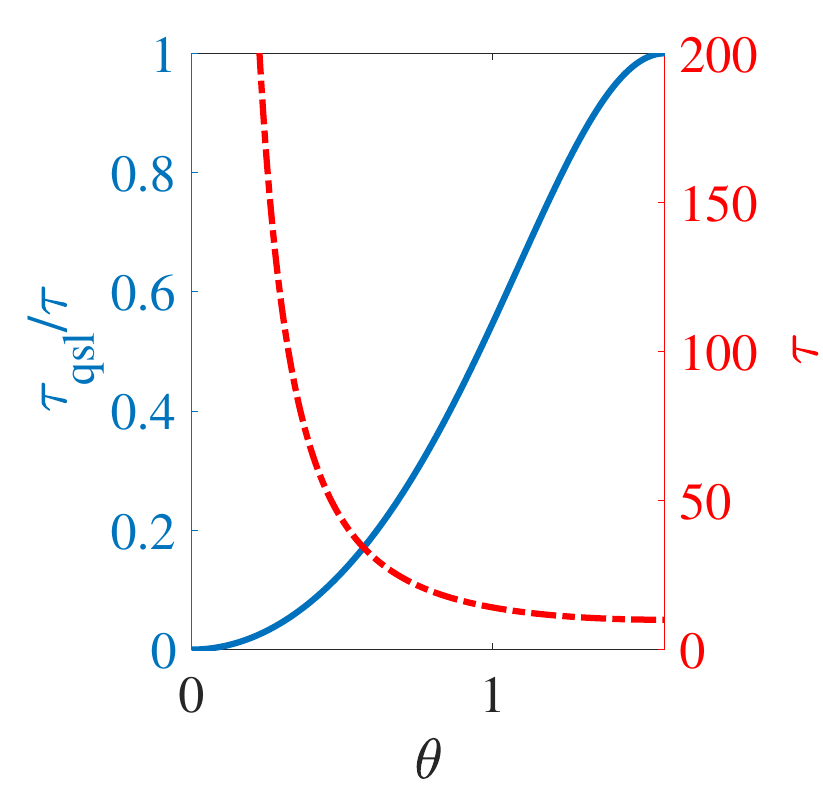}
\caption{(Left) The QSL time and evolution time for different initial
states. The solid lines are the optimal two-duration evolution paths from $%
\protect\rho _{0}$ and $\protect\rho _{\protect\tau }$ with $\protect\delta =%
\protect\gamma =1$ and $\protect\tau _{1}$ of different colors
distinguishing the two evolution durations. The dot-dashed lines are
obtained from the dephasing dynamics with the decay rate $\protect\gamma =1$%
. The blue, red, and light blue lines correspond to $\protect\psi =\protect%
\pi /2,\protect\pi /3,\protect\pi /4$, respectively. (Right) The QSL time
and evolution time versus $\protect\theta $.}
\label{figure}
\end{figure}

The above process shows the universal attainability of the QSL for qubit
states by a two-duration non-overlapping dynamics: unitary and non-unitary
processes. One can find that the dynamics will also saturate the QSL, if the
evolution path is through the maximally mixed state, i.e., $\rho
_{t}=p_{t}\rho _{0}+(1-p_{t})\frac{\mathbb{I}_{N}}{N},\label{N_geod}$ where
we require $\dot{p}_{t}\leq 0$ and $p_{0}=1$. A simple calculation shows
that the distance between the initial and the final states is $S(\rho
_{0},\rho _{\tau })=(1-p_{\tau })\sqrt{\mathrm{Tr}\rho _{0}^{2}-1/N}$, the
angular speed $\omega _{t}=0$, and the radial speed $u_{t}=-\dot{p}_{t}\sqrt{%
\mathrm{Tr}\rho _{0}^{2}-1/N}$. Hence the QSL reads $\frac{\tau _{qsl}}{\tau
}=\frac{1-p_{\tau }}{-\int_{0}^{\tau }\dot{p}_{t}dt}$. It is obvious that $%
\tau _{qsl}=\tau $. In usual, $p_{t}$ is monotonically decreasing and
asymptotically approaches zero in physics. In this sense, if the target
state is a steady state of the optimal dynamics, the QSL will be
asymptotically attainable. For example, the amplitude damping dynamics is
actually saturated for the maximally mixed state as the final state, but\ is
the asymptotically attainable for the ground state as the final state. The
numerical verification is taken for the evolution from $\rho _{0}=\rho
_{\tau }+\frac{1}{2}\sin {\psi }\sigma _{x}$ to $\rho _{\tau }=\frac{1}{2}%
\left( \mathbb{I}_{2}+\cos {\psi }\sigma _{z}\right) $ with $\psi \in
\lbrack 0,\pi /2]$ through a purely dephasing channel with the decay rate $%
\gamma $. The state at any moment $t$ is $\rho _{t}=\rho _{\tau }+e^{-\gamma
t}\sin {\psi }\sigma _{x}$. Fig. \ref{figure} (left) shows that the purely dephasing
dynamics lead to the evolution deviating from the optimal path, but our
two-duration dynamics can always achieve the QSL for different $\psi $ (the
detailed derivation is given in APPENDIX). The asymptotic attainability
corresponds to the case of $\psi =\pi /2$.

\section*{Physical meaning of the average speed: separation of unitary and
non-unitary dynamics}

Suppose an evolution from the initial qubit state $\rho _{0}$ as
\begin{equation}
\rho _{t}=e^{-\gamma t}e^{-iHt}\rho _{0}e^{iHt}+(1-e^{-\gamma t}){\mathbb{I}%
_{2}}/{2},  \label{case2}
\end{equation}%
where $\gamma $ denotes the dephasing factor and $H$ is a driving
Hamiltonian, then the angular and the radial speeds can be calculated as
\begin{equation}
\left\langle \omega _{t}\right\rangle _{\tau }=\sqrt{2}\Delta E\Gamma _{\tau
},\left\langle u_{t}\right\rangle _{\tau }=\sqrt{\mathrm{Tr}\rho _{0}^{2}-%
\frac{1}{2}}\gamma \Gamma _{\tau }.  \label{case2}
\end{equation}%
Thus the QSL time is given by direct substitution as $\tau _{qsl}={S(\rho
_{0},\rho _{\tau })}/{\left( \left\langle \omega _{t}\right\rangle _{\tau
}+\left\langle u_{t}\right\rangle _{\tau }\right) }$, with $\Delta E=\sqrt{%
\mathrm{Tr}\rho _{0}^{2}H^{2}-\mathrm{Tr}(\rho _{0}H)^{2}}$, and $\Gamma
_{\tau }=\frac{1-e^{-\gamma \tau }}{\gamma \tau }$. The driving energy
fluctuation and the dephasing contribute to the angular and the radial
speeds, respectively. As an illustration, we take $H=E\sigma _{x}$ with $E=%
\frac{\pi }{2}\cos ^{2}\theta $ and $\gamma =\sin ^{2}\theta $ to ensure the
average speed as a constant constraint. In Fig. \ref{figure} (right), we
compare QSL time dependent of $\theta $ for the initial state $\left\vert
0\right\rangle $ and the final state $\rho _{\tau }$ with $\tau =\gamma t=20$%
. It indicates that too weak dephasing (small $\theta $) leads to infinite
evolution time $\tau \rightarrow \infty $, and the greater deviation from
the QSL time $\tau _{qsl}$, the longer evolution time $\tau $. This is quite
consistent with our physical intuition about the different roles of the
driving and the decoherence.

\section*{Applications}

Eq. (\ref{qsl}) provides a lower bound on the optimal evolution time valid
for arbitrary-dimensional systems, and it provides an explicit construction
of the optimal dynamics for qubit evolutions. In this sense, QSL can be used in
different perspectives so long as the essence is about the optimal evolution
of states. For example, we can evaluate the time cost of quantum
computations. Quantum operations in universal quantum computations are always
decomposed into a series of evolutions of two energy levels. This is
equivalent to the series of evolutions between two two-energy-level states.
This includes two aspects: one is how to decompose the quantum computation
into two-energy-level evolutions; the other is how to implement each
two-energy-level evolution. Generally, these evolutions are not
time-optimal. As an example, we consider the evolution between two $N$%
-dimensional quantum states in a reasonable time duration with a given
decomposition strategy. We restrict ourselves in the representation of the
initial state, then one can convert the initial state to an intermediate
state isospectral to the final state by at most $N(N-1)/2$ single-parameter
amplitude-damping dynamics which are only acted on the $2\times 2$ subspace.
Thus the evolution time of this process can be written as $\tau _{1}=\sum
\tau _{1i}$ with $\tau _{1i}$ denoting the evolution time of the $i$th
amplitude-damping dynamics. Then one can use at most $N(N-1)/2$ unitary
evolutions corresponding the complex Givens rotations to convert the
intermediate state to the final expected state. The time can be given as $%
\tau _{2}=\sum \tau _{2i}$ with $\tau _{2i}$ denoting the time of the $i$th
Givens rotation. It is easy to find that all the mentioned dynamics evolve
along the geodesic of our QSL based Eq. (\ref{IC_jc}) and Eq. (\ref{IQ_jc}), and the total
operation time is $\tau =\tau _{1}+\tau _{2}$. $\tau $ is the least time
cost for the considered implementation of the quantum computation, and the
deviation from $\tau $ indicates the extra time cost.

\section*{ Physical Interpretation of the QSL}
We analyze the physical origin of our QSL in this section. Unlike conventional QSLs, our expression splits the evolution speed into two independent terms originating from quantum energy fluctuations and classical purity evolution, respectively.

The quantum term arises from energy uncertainty of an effective Hamiltonian, setting the minimal time cost for coherent reshaping under unitary or non-unitary dynamics, and is decoupled from incoherent population mixing. The classical dissipative term tracks purity variation, which accounts for dephasing and entropy production without coupling to coherent energy fluctuations. Our decomposition guarantees full algebraic separation of the two contributions.
This separation reveals two orthogonal bottlenecks for state transformation: one restricts coherent state rearrangement via energy uncertainty, while the other limits incoherent population redistribution through purity drift. Notably, Hamiltonian driving and dissipative channels share no intrinsic physical linkage; merging them into a single unified rate misrepresents the underlying physics. The separability also accounts for the full attainability of our QSL: coherent Hamiltonian fluctuations and purity-modulating dissipation can be tuned independently to optimize arbitrary state transitions without mutual speed suppression. Overall, this bipartite framework cleanly distinguishes coherent quantum constraints from incoherent classical mixing for all admissible dynamics within the qubit state space.
\section*{Discussion and conclusion}

Our work establishes a universal, attainable QSL for arbitrary qubit state
evolutions and provides a geometric framework to interpret and construct
time-optimal quantum dynamics. A distinguishing advantage of the bound is to
unify unitary and non-unitary quantum processes, with constraints rooted in
both the rate of purity change and the variance of the system's Hamiltonian.
It advances the understanding of QSLs and reveals the intrinsic connection
between geometric properties of quantum states, purity dynamics, and
Hamiltonian variance. In particular we propose a constructive method to
realize optimal dynamics that saturate this lower bound, verifying the
attainability of the QSL for any given pair of qubit states and transforming
it from a theoretical limit into a practical benchmark. This capability
enables quantitative assessment of the deviation of any given quantum
dynamics from the time-optimal performance, providing actionable insights
for the design and optimization of practical quantum computation protocols.
Our framework not only determines the shortest evolution path between
arbitrary qubit states but also characterizes the time-optimal dynamics,
filling a critical gap in existing research on QSLs.

Finally, we'd like to mention that (1) extending the geometric framework
to higher-dimensional quantum systems (beyond qubits) would be crucial for
the further research of QSLs and addressing complex quantum computations
with multi-qubit or high-dimensional encodings; (2) experimental validation
of the proposed optimal dynamics could impose further constraint on QSLs in
the practical scenario; (3) integrating the proposed framework with existing
decoherence mitigation techniques (e.g., error correction, dynamical
decoupling) could yield synergistic improvements in quantum computation
fidelity.

\section*{Acknowledgments}

This work was supported by the National Natural Science Foundation of China
under Grant No. 12575009.

\begin{appendix}

\begin{widetext}

\section{ $S$ is a good distance metric}

It's not difficult to observe that $S(\rho,\sigma)$ is invariant under exchanging $\rho$ and $\sigma$.  $S\geq 0$, and $S=0$ is equivalent to $\Theta=0$, $\mathcal{R}=0$.  When $\rho=\sigma$, it is easy to show that $S=0$. Now, let us show the inverse: when $S=0$, we have $\Theta=0$ or $\rho_\star=\mathbb I/N$, and meanwhile, $\mathcal R=0$. If the maximally mixed state is included, without loss of generality, let $\sigma=\mathbb I/N$, the former term immediately vanishes.  In addition, $\mathcal R(\rho,\mathbb I/N)=\sqrt{\mathrm{Tr}\rho^2-1/N}=0$  holds if and only if $\rho=\mathbb I/N$, i.e., $\rho=\sigma$. When the maximally mixed state is not included, $S(\rho,\sigma)=0$ indicates $\Theta(\rho,\sigma)=0$ and $\mathcal R(\rho,\sigma)=0$ are satisfied simultaneously. For the vanishing $\Theta$, according to the Cauchy-Schwarz inequality, we have
\begin{equation}\label{cs_ineq}
  \Theta(\rho,\sigma)=\arccos\frac{\mathrm{Tr}(\rho-\frac{\mathbb I}{N})(\sigma-\frac{\mathbb I}{N})}{\sqrt{\mathrm{Tr}\rho^2-\frac{1}{N}}\sqrt{\mathrm{Tr}\sigma^2-\frac{1}{N}}}\geq0,
\end{equation}
the equality holds only for $\rho=s\sigma+(1-s)\frac{\mathbb I}{N}$, $s\neq0$. Meanwhile, for $\mathcal{R}(\rho,\sigma)=0$, it means that $\rho$ shares the same purity with $\sigma$, which indicates $s=1$. In summary, $S(\rho,\sigma)=0$ is equivalent to $\rho=\sigma$.

To show that $S$ satisfies the triangle inequality.  We first show that $\Theta$ follows the triangle inequality when the maximally mixed state $\mathbb I/N$ is not involved. In fact, any function with the form of $\arccos\left\langle \bar M,\bar N\right\rangle$ is the Euclidean angle of input matrices, where $M,N\neq 0$ are Hermitian, and $\bar M=M/\sqrt{\mathrm{Tr}M^2}$ is the normalized matrix. It can be observed that $\Theta$ is actually the Euclidean angle of density matrices subtracted from $\mathbb I/N$, hence the triangle inequality is satisfied when $\mathbb I/N$ is not involved in the input states. As for the distance $\mathcal R$, which is the Euclidean distance for the purity space determined by a single parameter, the triangle inequality naturally holds.

For arbitrarily given density matrices $\rho$, $\sigma$, and $\delta$, we will show that the following inequality always holds, i.e.,
\begin{equation}\label{appa_tri_ineq}
  S(\rho,\sigma)\leq S(\rho,\delta)+S(\delta,\sigma).
\end{equation}
Without loss of generality, let $\mathrm{Tr}\rho^2\geq\mathrm{Tr}\sigma^2$.
We first assume that $\mathrm{Tr}\delta^2\geq\mathrm{Tr}\sigma^2$, then Eq. (\ref{appa_tri_ineq}) can be rewritten as
\begin{eqnarray}\label{appa1}
  \frac{2}{\pi}\sqrt{\mathrm{Tr}\sigma^2-\frac{1}{N}}\Theta(\rho,\sigma)+\mathcal{R}(\rho,\sigma)&\leq\frac{2}{\pi}\sqrt{\mathrm{Tr}\sigma^2-\frac{1}{N}}\left[\Theta(\rho,\delta)+\Theta(\delta,\sigma)\right]+\mathcal {R}(\rho,\delta)+\mathcal{R}(\delta,\sigma),
\end{eqnarray}
where the first inequality is obtained by the triangle inequalities of the function $\Theta$ and $\mathcal R$. In particular, when $\sigma=\mathbb I/N$, the triangle inequality for $\Theta$ is invalid, but the contribution of $\Theta$ vanishes due to the weighted factor $\sqrt{\mathrm{Tr}\sigma^2-1/N}$ being zero, hence the inequality in the first line is just the triangle inequality for $\mathcal R$.

When $\mathrm{Tr}\delta^2<\mathrm{Tr}\sigma^2$, the triangle inequality reads
\begin{eqnarray}\label{appa3}
  \frac{2}{\pi}\sqrt{\mathrm{Tr}\sigma^2-\frac{1}{N}}\Theta(\rho,\sigma)+\mathcal R(\rho,\sigma)&\leq&\frac{2}{\pi}\sqrt{\mathrm{Tr}\delta^2-\frac{1}{N}}\Theta(\rho,\sigma)+2\mathcal R(\sigma,\delta)+\mathcal R(\rho,\sigma)\notag\\
  &\leq&\frac{2}{\pi}\sqrt{\mathrm{Tr}\delta^2-\frac{1}{N}}\left[\Theta(\rho,\delta)+\Theta(\delta,\sigma)\right]+2\mathcal R(\sigma,\delta)+\mathcal R(\rho,\sigma)\notag\\
  &=&\frac{2}{\pi}\sqrt{\mathrm{Tr}\delta^2-\frac{1}{N}}\left[\Theta(\rho,\delta)+\Theta(\delta,\sigma)\right]+\mathcal R(\sigma,\delta)+\mathcal R(\rho,\delta)\notag\\
  &\leq&\frac{2}{\pi}\sqrt{\mathrm{Tr}\rho^2-\frac{1}{N}}\Theta(\rho,\delta)+\frac{2}{\pi}\sqrt{\mathrm{Tr}\sigma^2-\frac{1}{N}}\Theta(\delta,\sigma)+\mathcal R(\rho,\delta)+\mathcal R(\delta,\sigma),
\end{eqnarray}
where the first inequality is due to  $\Theta\leq\pi$, and the second inequality comes from the triangle inequality $\Theta$ for $\delta\neq\mathbb I/N$.  For the case of $\delta=\mathbb I/N$, the vanishing weighted factor $\sqrt{\mathrm{Tr}\delta^2-1/N}$ promises the inequality. The last inequality is obtained by $\mathcal R(\sigma,\delta)+\mathcal R(\rho,\sigma)=\mathcal R(\rho,\delta)$. Thus, one can obtain that $S$ satisfies the triangle inequality.

\section{The distance with respect to the closest pure states }
 For any pure state $\left\vert\psi\right\rangle\left\langle\psi\right\vert$ and mixed state $\rho$, one can always obtain the following triangle inequality:
\begin{equation}\label{appd_1}
  D_{\mathrm{Tr}}\left(\left\vert\psi\right\rangle\left\langle\psi\right\vert,\rho\right)\geq D_{\mathrm{Tr}}\left(\left\vert\psi\right\rangle\left\langle\psi\right\vert,\mathbb I/2\right)+D_{\mathrm{Tr}}\left(\rho,\mathbb I/2\right),
\end{equation}
where $D_{\mathrm{Tr}}(\rho,\sigma)=\mathrm{Tr}\sqrt{(\rho-\sigma)^2}$ is the trace distance. For a fixed $\rho$, the R.H.S. of Eq. (\ref{appd_1}) is constant because the trace distance $D_{\mathrm{Tr}}(\rho,\mathbb I/2)$ is only determined by the eigenvalues of $\rho$, and the inequality in Eq. (\ref{appd_1}) is saturated iff $\left\vert\psi\right\rangle\left\langle\psi\right\vert$, $\rho$ and $\mathbb I/2$ locate at the same geodesics related to the trace distance, that is,
\begin{equation}\label{appd_2}
  \rho=p\left\vert\rho\right\rangle\left\langle\rho\right\vert+\left(1-p\right)\frac{\mathbb I}{2}
\end{equation}
with positive $p$, here, we denote $\vert\rho\rangle$ as the closest pure state to $\rho$. Square both sides of the equality in Eq. (\ref{appd_2}) and take a trace, one can immediately find that $p=\sqrt{2\mathrm{Tr}\rho^2-1}$. Hence, we arrive at
\begin{equation}\label{appd_3}
  \left\vert\rho\right\rangle\left\langle\rho\right\vert=\frac{1}{\sqrt{2\mathrm{Tr}\rho^2-1}}\rho+\left(1-\frac{1}{\sqrt{2\mathrm{Tr}\rho^2-1}}\right)\frac{\mathbb I}{2}.
\end{equation}
If $\rho=\lambda\left\vert 0\right\rangle\left\langle 0\right\vert+(1-\lambda)\left\vert 1\right\rangle\left\langle 1\right\vert$, then Eq. (\ref{appd_3}) reads
\begin{equation}\label{appd_4}
  \left\vert\rho\right\rangle\left\langle\rho\right\vert=
  \begin{cases}
 \left\vert 0\right\rangle\left\langle 0\right\vert, & \mbox{if } \lambda> \frac{1}{2} \\
\left\vert 1\right\rangle\left\langle 1\right\vert, & \mbox{if }\lambda<\frac{1}{2}
\end{cases}.
\end{equation}

\section{Derivation of the QSL}
Based on the triangle inequality of $S$, we can directly arrive at the following result. For a fixed state pair $\rho_0$ and $\rho_\tau$, let $\rho_t$, $t\in[0,\tau]$, be a trajectory connecting $\rho_0$ and $\rho_\tau$ in the state space, then we have
\begin{equation}\label{triangle_ineq}
  S(\rho_0,\rho_\tau)\leq \int_0^\tau dt \left[ \frac{2}{\pi}\sqrt{\mathrm{Tr}\rho_t^2-\frac{1}{N}}\frac{\Theta(\rho_t,\rho_{t+dt})}{dt}+\frac{\mathcal R(\rho_t,\rho_{t+dt})}{dt}\right],
\end{equation}
where
\begin{eqnarray}
  \frac{\Theta(\rho_t,\rho_{t+dt})}{dt} &=& \frac{\sqrt{\mathrm{Tr}\dot\rho_t^2(\mathrm{Tr}\rho_t^2-\frac{1}{N})-(\mathrm{Tr}\rho_t\dot\rho_t)^2}}{\mathrm{Tr}\rho_t^2-\frac{1}{N}}, \label{metric1} \\
  \frac{\mathcal R(\rho_t,\rho_{t+dt})}{dt} &=& \frac{\left\vert\mathrm{Tr}\rho_t\dot\rho_t\right\vert}{\sqrt{\mathrm{Tr}\rho_t^2-\frac{1}{N}}}\label{metric2}
\end{eqnarray}

It means that $S$ is the real distance, and its infinitely form, i.e., square root of the related metric reads
\begin{equation}\label{appa_metric}
  ds=\min\left\{\sqrt{\mathrm{Tr}\rho_t^2-\frac{1}{2}},\sqrt{\mathrm{Tr}\rho_{t+dt}^2-\frac{1}{2}}\right\}\Theta(\rho_t,\rho_{t+dt})+\mathcal R(\rho_t,\rho_{t+dt}).
\end{equation}
To obtain the analytic expression of the metric, one can expand the term $\sqrt{\mathrm{Tr}\rho_{t+dt}^2-1/2}$ as
\begin{equation}\label{appa_expand}
  \sqrt{\mathrm{Tr}\rho_{t+dt}^2-\frac{1}{2}}=\sqrt{\mathrm{Tr}\rho_{t}^2-\frac{1}{2}}+O(dt),
\end{equation}
it can be noticed that the higher order term $O(dt)$ vanishes when multiplying the term $\Theta(\rho_t,\rho_{t+dt})$ which is the first order infinitely small, hence
\begin{equation}\label{appa_12}
  \sqrt{\mathrm{Tr}\rho_t^2-\frac{1}{2}}\Theta(\rho_t,\rho_{t+dt})=\sqrt{\mathrm{Tr}\rho_{t+dt}^2-\frac{1}{2}}\Theta(\rho_t,\rho_{t+dt}),
\end{equation}
then the form of the metric is clear. On the other hand, by using the Cauchy-Schwartz inequality for Eq. (\ref{metric2}), one can immediately find that $u_t$ is bounded by the amplitude of the changing rate of the eigenvalues of $\rho_t$ as follow:
\begin{equation}
    u_t=\frac{\mathcal R(\rho_t,\rho_{t+dt})}{dt}=\frac{\left\vert \mathrm{Tr}\Lambda_t\dot\Lambda_t\right\vert}{\sqrt{\mathrm{Tr}\Lambda_t^2-\frac{1}{N}}}=\frac{\left\vert \mathrm{Tr}\left(\Lambda_t-\frac{\mathbb I}{N}\right)\dot\Lambda_t\right\vert}{\sqrt{\mathrm{Tr}\Lambda_t^2-\frac{1}{N}}}\leq \sqrt{\mathrm{Tr}\dot\Lambda_t^2},
\end{equation}
where $\Lambda_t$ is the diagonal matrix consists of eigenvalue of $\rho_t$.

Next, we will derive the metric $\omega_t$. For infinitely closed input states $\rho_t$ and $\rho_{t+dt}$, the distance $\Theta$ reads
\begin{equation}\label{appc1}
  \cos\Theta(\rho_t,\rho_{t}+d\rho_t)=\cos\omega_t=1-\frac{\omega_t^2}{2}=\frac{\mathrm{Tr}\rho_t\left(\rho_{t}+d\rho_t\right)-\frac{1}{N}}{\sqrt{\mathrm{Tr}\rho_t^2-\frac{1}{N}}\sqrt{\mathrm{Tr}\left(\rho_{t}+d\rho_t\right)^2-\frac{1}{N}}},
\end{equation}
then expanding the term $1/\sqrt{\mathrm{Tr}\left(\rho_t+d\rho_t\right)^2-1/N}$ to the second order:
\begin{equation}\label{expand}
  \frac{1}{\sqrt{%
\mathrm{Tr}(\rho _{t}+d\rho _{t})^{2}-\frac{1}{N}}}=\frac{1-\frac{\mathrm{Tr}d\rho_t^2}{2\mathrm{Tr}\rho_t^2-\frac{1}{N}}-\frac{\mathrm{Tr}\rho_td\rho_t}{\mathrm{Tr}\rho_t^2-\frac{1}{N}}+\frac{3(\mathrm{Tr}\rho_td\rho_t)^2}{2(\mathrm{Tr}\rho_t^2-\frac{1}{N})^2}}{\sqrt{\mathrm{Tr}\rho_t^2-\frac{1}{N}}}
\end{equation}
Substituting Eq. (\ref{expand}) into Eq. (\ref{appc1}), then one can immediately check that $\omega_t$ is expressed as Eq. (\ref{appc}).

Next, we will show the metric
\begin{equation}\label{appc}
  \omega_t=\sqrt{\mathrm{Tr}\dot\rho_t^2-\frac{{\left(\mathrm{Tr}\rho_t\dot\rho_t\right)^2}}{\mathrm{Tr}\rho_t^2-\frac{1}{N}}}
\end{equation}
is finite.
By using the Cauchy-Schwarz inequality, one can immediately find that the second term under the square root is upper bounded by
\begin{equation}\label{appc2}
  \frac{\left(\mathrm{Tr}\rho_t\dot\rho_t\right)^2}{\mathrm{Tr}\rho_t^2-\frac{1}{N}}=\frac{\left[\mathrm{Tr}\left(\rho_t-\frac{\mathbb I}{N}\right)\dot\rho_t\right]^2}{\mathrm{Tr}\rho_t^2-\frac{1}{N}}\leq\frac{\mathrm{Tr}\left(\rho_t-\frac{\mathbb I}{N}\right)^2\mathrm{Tr}\dot\rho_t^2}{\mathrm{Tr}\rho_t^2-\frac{1}{N}}=\mathrm{Tr}\dot\rho_t^2,
\end{equation}
hence the R.H.S. of Eq. (\ref{appc2}) is finite due to the L.H.S. of Eq. (\ref{appc2}) is finite, it means that $\omega_t^2$ is sum of two finite function, which is finite as well, hence $\omega_t$ is finite. The proof is finished.

\section{The detailed derivation of the saturation of QSL}
To saturate the QSL for the fixed initial state
\begin{equation}
\rho _{0}=\lambda \left\vert 0\right\rangle \left\langle 0\right\vert
+(1-\lambda )\left\vert 1\right\rangle \left\langle 1\right\vert ,\lambda
\geq 1-\lambda ,  \label{initial_sta}
\end{equation}%
and final state
\begin{equation}
\rho _{\tau }=\frac{\mathbb{I}_{2}}{2}+\left(\eta-\frac{1}{2}\right)[\cos
\theta \sigma _{z}+\sin \theta (\sigma _{x}\cos \phi -\sigma _{y}\sin
\phi )],
\label{final_sta2}
\end{equation}%
under the constraint $\mathrm{Tr}\rho_\star^2=\mathrm{Tr}\rho_0^2\leq\mathrm{Tr}\rho_\tau^2$, we first drive the system by the Hamiltonian $H_{\phi}$ expressed as
\begin{equation}
H_{\phi }=\frac{\delta }{2}e^{i(\phi -\frac{\pi }{2})}\left\vert
0\right\rangle \left\langle 1\right\vert +h.c.,
\label{psi_H}
\end{equation}%
at the instant $t$, the system can be described by the density matrix
\begin{equation}\label{appb_ints}
\begin{split}
  \rho_{t}=\frac{\mathbb I_2}{2}+
        \left(\lambda-\frac{1}{2}\right)\left(\cos\delta t\left\vert 0\right\rangle\left\langle 0\right\vert+e^{i\phi}\sin\delta t \left\vert 0\right\rangle\left\langle 1\right\vert+e^{-i\phi}\sin\delta t\left\vert 1\right\rangle\left\langle 0\right\vert-\cos\delta t\left\vert 1\right\rangle\left\langle 1\right\vert\right)
        \end{split}
\end{equation}
it is not difficult to verify that
\begin{equation}\label{appb_rhot1}
  \rho_{\tau_1}=\frac{\mathbb I_2}{2}+\left(\lambda-\frac{1}{2}\right)\left(\cos\theta\left\vert 0\right\rangle\left\langle 0\right\vert+e^{i\phi}\sin\theta \left\vert 0\right\rangle\left\langle 1\right\vert+e^{-i\phi}\sin\theta\left\vert 1\right\rangle\left\langle 0\right\vert-\cos\theta\left\vert 1\right\rangle\left\langle 1\right\vert\right)
\end{equation}
shares identical eigenvectors of $\rho_\tau$ when $\tau_1=\theta/\delta$, it means that $\left[\rho_\tau,\rho_{\tau_1}\right]=0$. Within the duration $t\in[0,\tau_1]$, the radius speed is not involved, and the accumulation of angular speed reads
\begin{equation}\label{appb_w}
\begin{split}
  \int_{0}^{\tau_1}dt\omega_t&=\int_{0}^{\tau_1} dt\sqrt{\frac{\mathrm{Tr}\dot\rho_{t}^2\left(\mathrm{Tr}\rho_{t}^2-\frac{1}{2}\right)-\left(\mathrm{Tr}\rho_{t}\dot\rho_{t}\right)^2}{\mathrm{Tr}\rho_{t}^2-\frac{1}{2}}}
  =\int_{0}^{\tau_1} dt\sqrt{\mathrm{Tr}\dot\rho_{t}^2}\\
  &=\sqrt{2}\left(\lambda-\frac{1}{2}\right)\left( E_0-E_1\right)\tau_1=\sqrt{\mathrm{Tr}\rho_\star-\frac{1}{2}}\theta.\\
  \end{split}
\end{equation}
Now we successfully prepare an intermediate state $\rho_{\tau_1}$ with the form of Eq. (\ref{appb_rhot1}), subsequently we convert it to the final state through an amplitude damping channel:
\begin{equation}\label{appb_jc}
  \dot\rho_{t'}=\frac{\gamma}{2}\left(2\tilde{\sigma}_-\rho_{t'}\tilde{\sigma}_+-\left\{\tilde{\sigma}_+\tilde{\sigma}_-,\rho_{t'}\right\}\right),
\end{equation}
where $t'=t-\tau_1$, and $\tilde\sigma_i=U\sigma_iU^\dagger$ for $i=+,-$. The above equation is easily solved by adopting the transformation $U$ as
\begin{equation}\label{appb_jc2}
  U^\dagger\dot\rho_{t'}U=\frac{\gamma}{2}\left(2\sigma_-\tilde\rho_{t'}\sigma_+-\left\{\sigma_+\sigma_-,\tilde\rho_{t'}\right\}\right)
\end{equation}
with $\tilde\rho_{t'}=U^\dagger\rho_{t'}U$, and the solution reads
\begin{equation}\label{appb_jc2_solu}
  \tilde\rho_{t'}
         =\left[1-(1-\lambda)e^{-\gamma t'}\right]\left\vert0\right\rangle\left\langle 0\right\vert+(1-\lambda)e^{-\gamma t'}\left\vert 1\right\rangle\left\langle 1\right\vert,
\end{equation}
one can immediately check that at the instant $t'=\frac{1}{\gamma}\ln\frac{1-\lambda}{1-\eta}$ the system is transformed into the target state $\rho_\tau$ expressed as Eq. (\ref{final_sta2}), i.e., $\tau=\tau_1+\frac{1}{\gamma}\ln\frac{1-\lambda}{1-\eta}$. Meanwhile, within the duration $t\in[\tau_1,\tau]$, the eigenvectors of $\rho_t$ remain unchanged, and hence the angular speed vanishes. The accumulation of the radial speed is
\begin{equation}\label{appb_jc2_radspeed}
  \int_{\tau_1}^{\tau}dt u_t=\int_{\tau_1}^{\tau} dt\sqrt{2}(1-\lambda)\gamma e^{-\gamma t}=\sqrt{2}\left(\eta-\lambda\right).
\end{equation}
Totally, the accumulation of the evolution speed coincides with the distance between the initial state and the target state:
\begin{equation}\label{appb_jc_speed}
  \begin{split}
     \int_0^\tau dt\omega_t= & \int_0^\tau dt\omega_t=\sqrt{\mathrm{Tr}\rho_\star^2-\frac{1}{2}}\theta=\sqrt{\mathrm{Tr}\rho_\star^2-\frac{1}{2}}\Theta(\rho_0,\rho_\tau) \\
     \int_0^\tau dt u_t=  & \int_{\tau_1}^{\tau}dt u_t=\sqrt 2\left(\eta-\lambda\right)=\mathcal R(\rho_0,\rho_\tau),
  \end{split}
\end{equation}
which indicates that the QSL is saturated.

\section{The optimal dynamics for the first numerical example}
In this section, we will show that how to obtain the optimal Hamiltonian for the state pair given as $\rho_0=\frac{1}{2}\left(\mathbb I_2+\sin{\psi}\sigma_x+\cos{\psi}\sigma_z\right)$ and $\rho_\tau=\frac{1}{2}\left(\mathbb I_2+\cos{\psi}\sigma_z\right)$ with $\psi\in[0,\pi/2]$. Under the matrix base of the eigenvectors of $\rho_\tau$, it can be seen that the eigenvectors of $\rho_0$ and $\rho_\tau$ can be expressed as
\begin{equation}
    \left\vert0\right\rangle=\begin{pmatrix}
        \sin{\psi/2}\\
        \cos{\psi/2}\end{pmatrix},\ \left\vert1\right\rangle=
        \begin{pmatrix}\cos{\psi/2}
        \\
        \sin{\psi/2}
    \end{pmatrix},
\left\vert g\right\rangle=\begin{pmatrix}
    0\\1
\end{pmatrix},\
\left\vert e\right\rangle=\begin{pmatrix}
    1\\0
\end{pmatrix},
\end{equation}
respectively, where $\left\vert 0\right\rangle$ and $\left\vert g\right\rangle$ are the eigenvectors corresponding to the larger eigenvalue. Under representation of $\rho_0$, now we can obtain the amplitude damping channel as
\begin{equation}
    \rho_t=e^{-\gamma t}\vert 0\rangle\langle 0\vert+\left(1-e^{-\gamma t}\right)\vert 1\rangle\langle 1\vert=\frac{1}{2}\begin{pmatrix}
        1+(1-2e^{-\gamma t})\cos\psi & \sin\psi\\
        \sin\psi & 1-(1-2e^{-\gamma t}\cos\psi)
    \end{pmatrix}
\end{equation}
for $t\in[0,\tau_1]$ with $\tau_1=\frac{1}{\gamma}\ln[2/(1+\cos\psi)]$ to convert the initial state as the immediate state $\rho_{\tau_1}$. On the other hand, It is not difficult to find that the relationship
\begin{equation}
    \left\vert g\right\rangle=\cos\frac{\psi}{2}\left\vert 0\right\rangle-\sin\frac{\psi}{2}\left\vert 1\right\rangle,\ \left\vert e\right\rangle=\sin\frac{\psi}{2}\left\vert 0\right\rangle+\cos\frac{\psi}{2}\left\vert 1\right\rangle,
\end{equation}
according to Eq. (\ref{psi_H}), one can immediately find that the optimal Hamiltonian reads
\begin{equation}
    H_{\pi}=\frac{\delta}{2}\begin{pmatrix}
        0 & -i\\
        i & 0
    \end{pmatrix}
\end{equation}
with the spectral width‌ of energy $\delta=E_0-E_1$. Driven by the optimal Hamiltonian, one can convert the immediate state as the target state $\rho_\tau$ within the duration $t\in[\tau_1,\tau_2]$ with $\tau_2=\psi/\delta$.
\end{widetext}
\end{appendix}
\bibliography{reference}

\end{document}